\documentclass[aps,prx,reprint,superscriptaddress]{revtex4-2}
\usepackage{xcolor}
\usepackage{algorithm}
\usepackage{float}
\usepackage{algpseudocode}
\usepackage{amsmath}
\usepackage{amssymb}
\usepackage{hyperref}
\usepackage{enumitem}
\usepackage{graphicx}
\usepackage{braket}
\usepackage{multirow} 
\usepackage{booktabs}
\usepackage{fontspec}
\usepackage{polyglossia}
\setdefaultlanguage{english}

\usepackage[normalem]{ulem} 
\usepackage{cleveref}

\algnewcommand\Input{\item[\textbf{Input:}]}
\algnewcommand\Output{\item[\textbf{Output:}]}

\begin{document}

% Use the \preprint command to place your local institutional report
% number in the upper righthand corner of the title page in preprint mode.
% Multiple \preprint commands are allowed.
% Use the 'preprintnumbers' class option to override journal defaults
% to display numbers if necessary
%\preprint{}

%Title of paper
\title{Hamiltonian-informed feedback control of spin qubits through parameter estimation}

% repeat the \author .. \affiliation  etc. as needed
% \email, \thanks, \homepage, \altaffiliation all apply to the current
% author. Explanatory text should go in the []'s, actual e-mail
% address or url should go in the {}'s for \email and \homepage.
% Please use the appropriate macro foreach each type of information

% \affiliation command applies to all authors since the last
% \affiliation command. The \affiliation command should follow the
% other information
% \affiliation can be followed by \email, \homepage, \thanks as well.
% \author{Usama Ahsan}
%\email[]{Your e-mail address}
%\homepage[]{Your web page}
%\thanks{}
%\altaffiliation{}
% \affiliation{UNSW}
% \author{Auth2}
%\email[]{Your e-mail address}
%\homepage[]{Your web page}
%\thanks{}
%\altaffiliation{}
% \affiliation{UNSW2}
%Collaboration name if desired (requires use of superscriptaddress
%option in \documentclass). \noaffiliation is required (may also be
%used with the \author command).
%\collaboration can be followed by \email, \homepage, \thanks as well.
%\collaboration{}
%\noaffiliation

\author{Usama~Ahsan}
\email[Corresponding author: ]{u.ahsan@unsw.edu.au}
\affiliation{School of Electrical Engineering and Telecommunications, University of New South Wales, Sydney, NSW, Australia}

\author{Sebastian~Pauka}
\affiliation{Emergence Quantum, A31 Sydney Nanoscience Hub, The University of Sydney, NSW, Australia}

\author{Santiago~Serrano}
\affiliation{School of Electrical Engineering and Telecommunications, University of New South Wales, Sydney, NSW, Australia}
\affiliation{Diraq Pty. Ltd, Sydney, NSW, Australia}

\author{Kevin~S.~Guo}
\altaffiliation[Present address: ]{Department of Physics, University of Basel}
\affiliation{School of Electrical Engineering and Telecommunications, University of New South Wales, Sydney, NSW, Australia}

\author{Ensar~Vahapoglu}
\affiliation{School of Electrical Engineering and Telecommunications, University of New South Wales, Sydney, NSW, Australia}
\affiliation{Diraq Pty. Ltd, Sydney, NSW, Australia}

\author{Brendan~Harlech-Jones}
\affiliation{Emergence Quantum, A31 Sydney Nanoscience Hub, The University of Sydney, NSW, Australia}

\author{Paul~Steinacker}
\affiliation{School of Electrical Engineering and Telecommunications, University of New South Wales, Sydney, NSW, Australia}
\affiliation{Diraq Pty. Ltd, Sydney, NSW, Australia}

\author{Arne~Laucht}
\author{Andrew~Dzurak}
\author{Andre~Saraiva}
\author{Gerardo~A.~Paz-Silva}
\author{MengKe~Feng}
\email[Corresponding author: ]{mengke.feng@unsw.edu.au}

\affiliation{School of Electrical Engineering and Telecommunications, University of New South Wales, Sydney, NSW, Australia}
\affiliation{Diraq Pty. Ltd, Sydney, NSW, Australia}

% \date{\today}

\begin{abstract}
Robust quantum computation relies on high-fidelity qubits that retain quantum information with minimal error. Because of the scale of quantum devices, qubits are easily influenced by various environmental noise sources. This can change their physical properties, causing the associated control system to miscalibrate from its original configuration. Therefore, we must constantly retune the quantum device to maintain high-fidelity operations. For precise calibration, these drifting parameters need to be corrected as they arise during an experiment, using a closed-loop calibration procedure. In this work, we used silicon qubits to develop an approach that uses experimental sequences and associated measurement results to estimate the Larmor and Rabi offsets and recalibrate the corresponding control parameters. This method is benchmarked using gate-set tomography (GST) sequences, in which known Larmor and Rabi offsets are introduced and later estimated. For rigorous evaluation, this tool is also tested as a corrective feedback mechanism. We conducted GST and quantum process tomography (QPT) experiments, introduced a known offset, and showed that the method automatically identified and corrected the error for the next iteration, without human intervention. This framework can serve as an analytical tool for characterising experiments, and has the potential to be deployed as a feedback mechanism.

\end{abstract}

% insert suggested keywords - APS authors don't need to do this

% \keywords{Silicon qubits, spin qubits, Larmor offset, Rabi offset, SPAM, DGX, feedback, particle swarm optimization, artificial intelligence}

%\maketitle must follow title, authors, abstract, and keywords
\maketitle

% body of paper here - Use proper section commands
% References should be done using the \cite, \ref, and \label commands
\section{Introduction}

\begin{figure*}[t]
    \centering
\includegraphics[width=\textwidth]{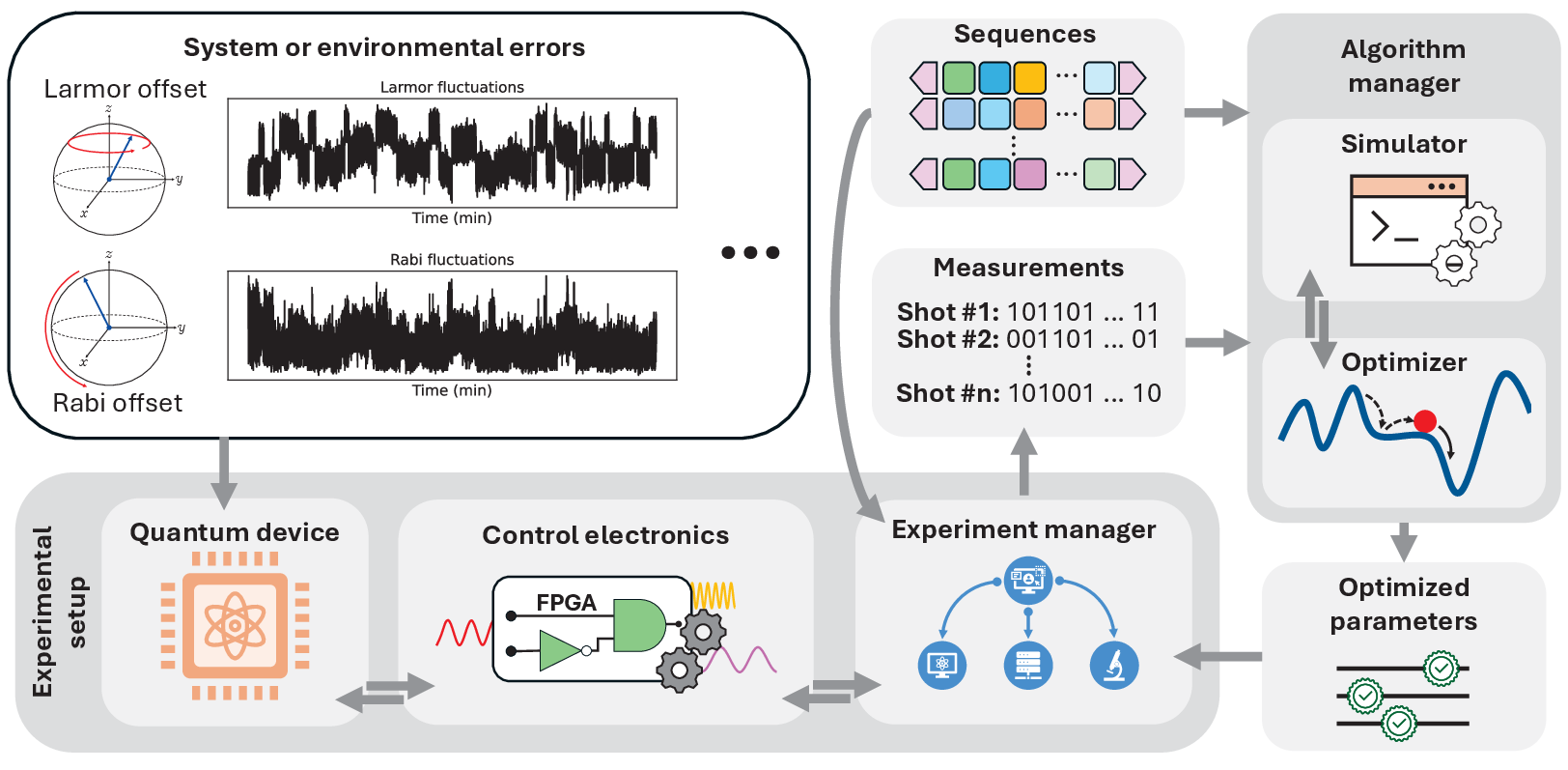}
    \caption{High-level system architecture diagram. An experimental setup includes a quantum device and control hardware. It receives the sequences and returns the measurement outcomes. The system can interact with the environment, which can lead to Larmor and Rabi offsets and other errors. The algorithm manager block illustrates the workflow of the proposed method: the data is ingested by the optimiser, which internally runs a simulator and optimises the parameters. Once the process is completed, the tool returns the optimised set of parameters.}
    \label{fig:Overview}
\end{figure*}

Quantum computing offers an alternative computational paradigm that could address problems that are intractable for classical computers~\cite{renner_quantum_2023,harrow_quantum_2017,shaydulin_evidence_2024}. To ensure reliable computations, we require high-fidelity qubit operations. Qubits can be easily influenced by various noise sources and unwanted interactions with their environment, leading to errors in gate operations. Moreover, the control system parameters may drift over time, leading to unwanted miscalibration and fidelity degradation. To address these issues, studies have been conducted to examine and mitigate these sources of error \cite{figueroa-romero_randomized_2021, helsen_general_2022, gu_benchmarking_2023, gullans_compressed_2024, chan_assessment_2018, seedhouse_wavelet_2025}. However, these analyses may require additional runtime to characterise the qubit \cite{tripathi_benchmarking_2025}. As quantum systems scale and are increasingly integrated with classical hardware, calibration algorithms need to become part of the orchestration process for fault-tolerant quantum algorithms. Calibration overhead can interrupt quantum-computing workflows, so studies are being conducted to manage quantum resources in distributed systems \cite{ravi_adaptive_2021, bacher_quantum_2025}. For a quick analysis and calibration of quantum devices, a heuristic-based estimation tool is needed, which allows post-experiment calibration and data processing to be performed without manual intervention from the experimentalist. This approach enables quantum experiments to run while unitary errors are identified and compensated in situ through continuous calibration and parameter estimation, and bespoke methods can address stochastic errors. This dynamic correction of deterministic errors can maintain overall quantum gate performance.

Qubits are generally considered open systems that interact with their environment. Multiple noise sources, such as charge noise \cite{ye_characterization_2024,rudolph_long-term_2019}, thermal fluctuations \cite{petit_spin_2018}, and other environmental perturbations, can induce decoherence and control errors in silicon-based qubits. However, developing a comprehensive methodology to address all possible noise sources is challenging. Various calibratable parameters maintain silicon qubit performance, including Larmor frequency, Rabi frequency, microwave pulse duration, and DC gate voltages \cite{vandersypen_interfacing_2017}. These parameters often fluctuate \cite{dumoulin_stuyck_silicon_2024, capannelli_tracking_2025}, and managing these constantly changing parameters increases the experimental workload. In this context, an automated framework that estimates these parameters directly from experimental outcomes can reduce computational complexity and improve overall quantum device utilisation by leveraging data from ongoing experiments. When dedicated feedback is not practicable, processing measurement outcomes and estimating errors can provide insight into unwanted noise interactions. This benefits large quantum circuit executions by enhancing post-experiment data analytics. Moreover, it offers an effective solution by assisting in automated device retuning, thereby minimising device downtime. 

Therefore, this work focuses on the Larmor and Rabi offsets ($\Delta\mathrm{L}$ and $\Delta\mathrm{R}$, respectively). $\Delta\mathrm{L}$ arise from variations in the static magnetic field ($B_z$), interactions with surrounding nuclear spins, and charge noise coupled through spin–orbit interaction, which shift the spin's Larmor precession frequency from its nominal value, resulting in phase errors (z-axis rotation error)~\cite{takeda_optimized_2018}.
$\Delta\mathrm{R}$ appears when the driving-field amplitude changes, causing spins to over- or under-rotate and resulting in inaccurate qubit manipulations. Both $\Delta\mathrm{L}$ and $\Delta\mathrm{R}$ produce coherent unitary errors, making their calibration and correction procedures experimentally manageable \cite{feng_estimating_2016, wallman_estimating_2015}.
We develop a tool to estimate the silicon qubit driving frequencies without extensive post-experiment data processing. The method uses only the experimental sequences and measurements to estimate $\Delta\mathrm{L}$ and $\Delta\mathrm{R}$. This work aims to create an efficient mechanism that can serve as a tool for qubit evaluation and correction in experiments. It can be used by interleaving it with quantum experiments to monitor drifts without performing any additional calibration sequences. The method explored here is not an extensive analysis of noise sources, but one that distils the key unitary errors that can be corrected via the adjustment of a specific experimental parameter. This will allow long circuits to run with minimal interruption, as the same experiment is used for both computation and characterisation.

A comprehensive overview of the workflow is presented as follows. $\Delta\mathrm{L}$ and $\Delta\mathrm{R}$ cause control signals to deviate from the calibrated baseline, reducing gate fidelities. When performing an experiment, the quantum sequences are passed to the management layer, which acts as an interface between high-level experiment design and the low-level control electronics. This layer also collects and records the device's output responses. After the experiment is completed, the observed measurement outcomes and executed sequences are relayed to the estimator tool. The framework internally initialises a parameterised quantum simulator and optimises its parameters using an evolutionary algorithm. The optimiser minimises the difference between simulated and experimental measurements, providing the most likely offsets appearing in the physical device. The resulting estimates not only facilitate the correction of qubit miscalibrations but also enable a digital twin of the silicon qubit, which can be leveraged for further device characterisation. An overview of this architecture is illustrated in \Cref{fig:Overview}. 

\Cref{sec:method-design} describes the methodology of the framework, the required components of the tool, and the working mechanism of each algorithm block.
In \Cref{sec:simulation}, the tool is evaluated using simulated data under a range of Larmor and Rabi offsets.
\Cref{sec:experiment} discusses the tool's performance on the experimental data. A series of experiments are conducted by offsetting the Larmor and Rabi frequencies and the tool's characterisation capability is assessed on realistic quantum experiments. Afterwards, the experimentally applied offsets are compared with their respective estimates.
\Cref{sec:feedback} discusses a forward approach to using the proposed tool for feedback. This is evaluated on two different devices using two different sets of experiments to assess its robustness and overall performance.
Finally, \Cref{sec:Discussions} provides a discussion on the performed experiments, limitations of the tool and possible future directions.

\section{Methodology}
\label{sec:method-design}
A single-qubit Hamiltonian under the rotating wave approximation is typically expressed as follows \cite{zhang_semiconductor_2019}:
\begin{equation}\label{eqn:hamiltonian}
    H_G \approx \frac{1}{2}\delta\sigma_z + \frac{1}{2}\Omega\sigma_G ;\quad G \in \left\{ x,y \right\}.
\end{equation}
$\delta$ denotes the Larmor detuning and $\Omega$ represents the Rabi frequency. The Pauli operators $\sigma_x$ and $\sigma_y$ correspond to rotations about the x- and y-axes, respectively. By modifying these parameters, the qubit can be driven to implement a quantum gate. In order to achieve high-fidelity operations, the Larmor offset should be zero, so that $\Omega$ fully determines the evolution in the relevant basis. Experimentally, these conditions are challenging to maintain due to hardware imperfections, noise and other environmental factors \cite{martinez_variability_2022, dumoulin_stuyck_silicon_2024, capannelli_tracking_2025}. When a quantum state is measured, it yields either 1 or 0, thereby losing quantum information. To obtain reliable results, the circuit is executed multiple times (referred to as \textit{shots}) to build a statistical consensus, which is subsequently interpreted as a probability. The proposed method utilises these probabilities to estimate the qubit parameters. This enables fast recalibration, without extensive experimental analysis or qubit characterisation. This approach does not require specialised gate sequences, provided the experiment is informationally complete. Furthermore, by reusing the same measurement data, this method substantially reduces computational time and space overhead.

\subsection{Algorithm development}
The method is constructed using two distinct algorithm blocks.
\begin{enumerate}[label=(\alph*)]
    \item A \textit{simulator} that produces the expected outcomes of a quantum circuit based on pre-defined $\Delta\mathrm{L}$ and $\Delta\mathrm{R}$.
    
    \item An \textit{optimiser} that minimises the mean squared error between experimental ($\mathrm{P}$) and simulated measurement probability ($\tilde{\mathrm{P}}$).
    
    \begin{equation}\label{eqn:mse}
        \operatorname{MSE}(\mathrm{P},\tilde{\mathrm{P}})
        = \frac{1}{n}\sum_{i=1}^{n} \left(\mathrm{P}_i-\tilde{\mathrm{P}}_i\right)^2
    \end{equation}
    
    This is done by tuning the simulator parameters ($\Delta\mathrm{L}$ and $\Delta\mathrm{R}$) to best match the experimental results.

\end{enumerate}

\subsubsection{Simulator}
In this work, the simulator is an independent module that takes as input the quantum circuits and the respective Hamiltonian parameters and outputs their evaluations. This simulator is deliberately defined to be agnostic to the implementation of the gates so that it can be adapted to different qubit modalities but also is not influenced in any way by the optimiser. Moreover, once we complete the optimisation, the same simulator block can serve as a digital mirror of the physical qubit, allowing the qubit to be studied in simulations instead of having to repeat the experiments. This detachment of the simulator makes it easier to implement in parallel processing, reducing overall computation time. To keep our method generalised and results compatible with the experimental results, we used the following Hamiltonian:

\begin{equation}\label{eqn:simulated_hamiltonian}
    H_G(\Delta\mathrm{L}, \Delta\mathrm{R}) = \alpha\Delta\mathrm{L}\sigma_z + \beta (1+\Delta\mathrm{R}) \sigma_G.
\end{equation}
In this equation, $\alpha$ and $\beta$ are hardware specific parameters, $\Delta\mathrm{L}$ and $\Delta\mathrm{R}$ are the Larmor and Rabi offset, respectively. The working principle of the simulator is mentioned in \Cref{alg: Simulator}. 

\begin{algorithm}[H]
\caption{Simulator implementation}
\label{alg: Simulator}
\begin{algorithmic}[1]

\Input Larmor offset ($\Delta\mathrm{L}$), Rabi offset ($\Delta\mathrm{R}$), list of sequences for a given experiment ($\mathcal{S}$), initial density matrix ($\rho$), and positive operator-valued measurement ($E$). %POVM updated
\Output Simulated probabilities vector ($\tilde{\mathrm{P}}$)

\State $\mathcal{G} \gets$ Generate a unitary gate set using \Cref{eqn:simulated_hamiltonian}
     
\For{each s in $\mathcal{S}$}
\State $\tilde{U} \gets \prod \limits_{g \in s} \mathcal{G}[g]$

\State $\rho ' \gets \tilde{U}\rho\tilde{U}^\dag$ \label{alg:line:UrhoUdag}
    \State $\tilde{\mathrm{P}}_{s} \gets$ Evaluate Tr($E\rho '$)
    \EndFor \label{algline:simReturn}
\State \Return $\tilde{\mathrm{P}}$ 
\end{algorithmic}
\end{algorithm}

\subsubsection{Optimiser}
% The objective of the optimiser in this work is to tune the qubit parameters so that the simulated results matches more closely to the targeted result, which could either come from an another simulator or an actual experiment itself. In this work, we used particle swarm optimisation \cite{zhang_comprehensive_2015, bonyadi_particle_2017}, which is an evolutionary AI algorithm using Python library PySwarms \cite{miranda_pyswarms_2018}.

The objective of the optimiser is to systematically adjust the simulator parameters to minimise the MSE between simulated outcomes and experimental results. In this study, the covariance matrix adaptation evolution strategy (CMA-ES) serves as the optimisation module implemented in the Optuna framework \cite{hansen_cma_2023, akiba_optuna_2019, nomura_cmaes_2026}. This evolutionary method is suitable for non-convex black-box optimisation problems because it requires no prior information about the offsets. However, other relevant optimisers can also achieve the desired result.
% \Cref{alg: Optimizer} provides a generic optimisation mechanism of optimiser to estimate $\Delta\mathrm{L}$ and $\Delta\mathrm{R}$.

% \begin{algorithm}[H]
% \caption{Optimization mechanism}
% \label{alg: Optimizer}
% \begin{algorithmic}[1]

% \Input $\mathcal{S}, \mathcal{P}$
% \Output $e, \Delta\mathrm{L}, \Delta\mathrm{R}$

% \While{$e$ is not within tolerance}
% \State $\tilde{\mathcal{P}} \gets$ Call simulator (see \Cref{alg: Simulator})
% \State $e \gets$ MSE($\mathcal{P}, \tilde{\mathcal{P}}$)\Comment{mean square error}
% \State Optimize $\Delta\mathrm{L}, \Delta\mathrm{R}$
% \EndWhile
% \State \Return $e, \Delta\mathrm{L}, \Delta\mathrm{R}$
% \end{algorithmic}
% \end{algorithm}

\section{Benchmarking with simulated data} \label{sec:simulation}

\begin{figure*}[ht]
    \centering
    \includegraphics[width=\textwidth]{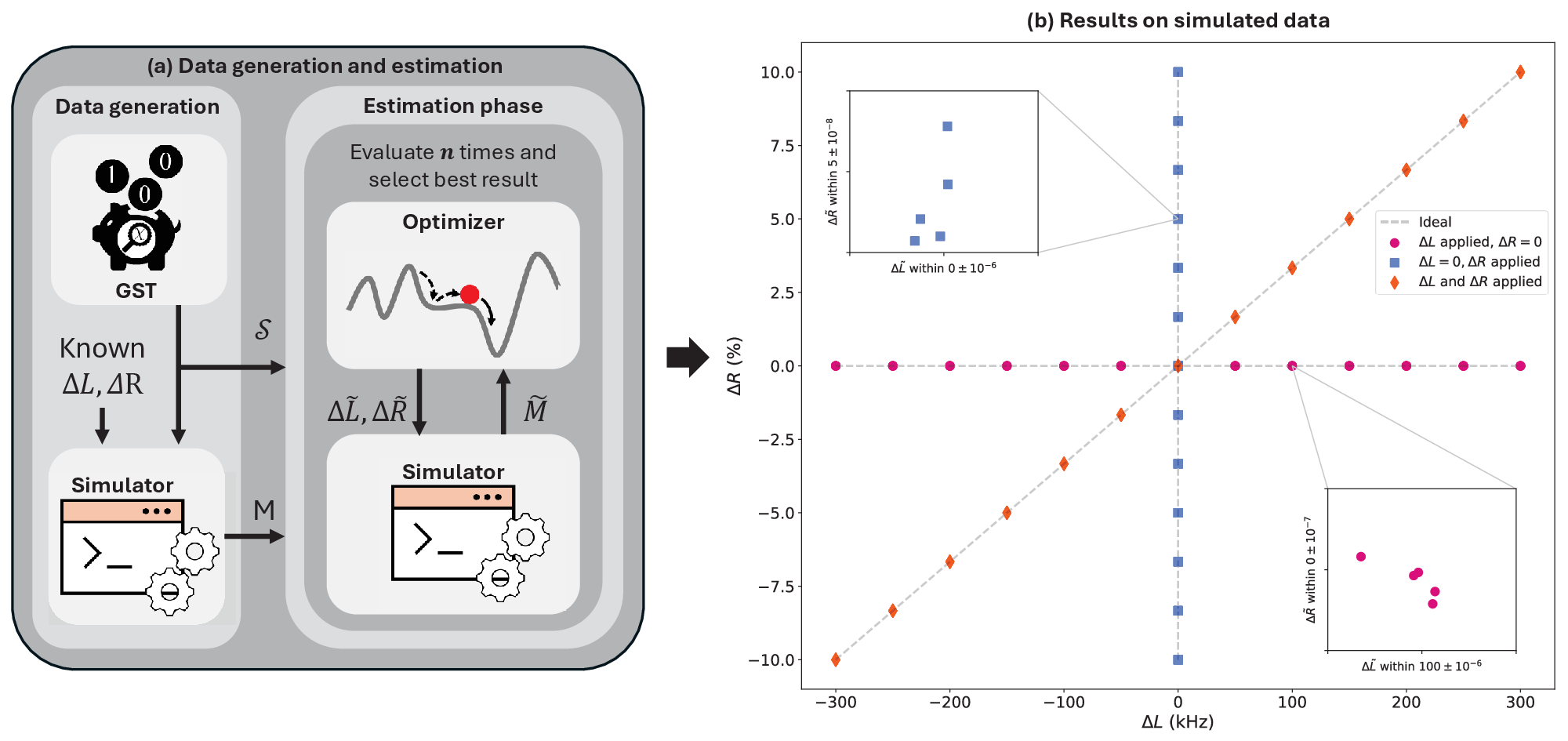}
    %\includesvg[width=\textwidth{Figures/FIGURE_simulated_data_no_spam.svg}
    % Figures/simulated_analsysis.png
    \caption{Analysis of the tool on the simulated data is performed, and the corresponding results are presented. (a) Illustrates the data-generation and estimation phase. Standard GST sequences were used and provided to the simulator to generate the measurements based on known $\Delta\mathrm{L}$ and $\Delta\mathrm{R}$. The sequences and simulated probabilities are later sent to the tool to estimate the applied offset. (b) A comparison between the applied offsets and the estimated offsets is performed. Data points closer to the ideal line indicate that the method successfully extracted the applied offsets. We performed 5 independent analyses of the same data generation. The estimator correctly estimated the input offsets under some tolerance.}
    \label{fig:simulated_no_spam_data}
\end{figure*}

To demonstrate the capability of the proposed method, we evaluated its performance using simulated data with predefined offsets. This allows for a direct assessment of the method's effectiveness. To generate the data, we reused the simulator described in \Cref{alg: Simulator} and implemented single-qubit gate-set tomography (GST) sequences \cite{greenbaum_introduction_2015, nielsen_gate_2021}. We conducted three distinct experiments, each containing a distinct set of $\Delta\mathrm{L}$ and $\Delta\mathrm{R}$ values to evaluate the potential of the proposed method.

\begin{enumerate}
    \item \textbf{Larmor sweep experiment:} Throughout this experiment, the $\Delta\mathrm{R}$ is kept fixed at 0, and we deliberately introduced the $\Delta\mathrm{L}$ within the range of ${\pm 300\ \mathrm{kHz}}$. This introduces an additional Z-rotation along with the applied gate, causing a phase error. This allows probing the qubit and implementing realistic detuning errors. 

    \item \textbf{Rabi sweep experiment:} For this experiment series, $\Delta\mathrm{L}$ is maintained at 0, while $\Delta\mathrm{R}$ is modified between $\pm10\%$ of the Rabi frequency. This introduces rotational errors in the qubit and replicates the practical issues of under- and over-rotation.
    
    \item \textbf{Two-axis sweep experiment:} To further validate the method’s effectiveness, we simultaneously swept both $\Delta\mathrm{L}$ and $\Delta\mathrm{R}$ to ensure that the estimation algorithm is not biased when either parameter is 0.
    
\end{enumerate}

For all of these experiment categories, we have known $\Delta\mathrm{L}$, $\Delta\mathrm{R}$, quantum sequences, and corresponding outcome probabilities. The tool only ingest the sequences and measurements and infers the applied offsets. Because the optimiser does not know the original offsets applied in the data, its optimised outputs are compared with the known $\Delta\mathrm{L}$ and $\Delta\mathrm{R}$ values to benchmark its performance.

Evolutionary algorithms are good at optimising complex landscapes; however, they can get stuck at local minima~\cite{larsen_premature_2016}. If the error surface has multiple minima, it would be difficult to determine if the model has reached the global minimum.
To resolve this issue, the optimiser is executed multiple times, ensuring no data is shared between them. This approach ensures that the algorithm starts from different points, providing a comprehensive understanding of the error surface. We select the parameter set that yields the lowest error~\cite{marti_multi-start_2025}. This procedure is presented in \Cref{alg: multi-run-optim},
% To ensure repeatability of the proposed method, we executed the tool five times independently.
and the result of this analysis is presented in \Cref{fig:simulated_no_spam_data}. It can be observed that the tool accurately recovers the applied offsets across all experiments. In repeated trials, the method reliably estimates the Larmor and Rabi offsets within some error tolerance. The tool achieves the optimal solution even when both offsets are present. While this demonstrates repeatability and reliability, it does not ensure optimal convergence in experimental scenarios. Real devices contain multiple sources of noise that interact with the qubit and may introduce errors into the measured data. Noisy data can alter the model's underlying loss landscape, potentially leading to suboptimal convergence. To address this, the following sections examine experimental data to further characterise the robustness of the method.

\begin{algorithm}[H] % H ensures it is placed exactly here
\caption{Multi-start strategy}
\label{alg: multi-run-optim}
\begin{algorithmic}[1]

\Input $\mathcal{S}, \mathrm{P}$
\Output $e, \Delta\mathrm{L}, \Delta\mathrm{R}$

\State error $\gets \infty$

\For {$n$ times}
% \State $ e, \Delta\mathrm{L}, \Delta\mathrm{R} \gets$ Call \Cref{alg: Optimizer}

\While{$e$ is not within tolerance}
\State $\tilde{\mathrm{P}} \gets$ Call simulator (see \Cref{alg: Simulator})
% \State $e \gets$ MSE($\mathcal{P}, \tilde{\mathcal{P}}$)\Comment{mean square error}
\State $e \gets$ Evaluate \Cref{eqn:mse}
\State Optimize $\Delta\mathrm{L}, \Delta\mathrm{R}$
\EndWhile

\If{$e \leq$ error}
\State Record $ e, \Delta\mathrm{L}, \Delta\mathrm{R}$
\State error $\gets e$ 
\EndIf
\EndFor
\State \Return $e, \Delta\mathrm{L}, \Delta\mathrm{R}$

\end{algorithmic}
\end{algorithm}

\section {Experimental Evaluation and Feedback Analysis}

% \subsection{Experiment design and characterization}
% To keep the results comparable and consistent we used the same set of sequences which we used in the simulation phase. The number of sequences for all of the experiments is 1129 with each having 50 shots.
% % During execution, we first looped over all of the sequences which is repeated by the number of shots. This is done to distribute any error, drifts, etc. across all of the sequences.
% The gate set used in our experiment is $\mathcal{G} = \{I, X^{\frac{\pi}{2}}, Y^{\frac{\pi}{2}}\}$ and the measurement is done on the $z$-axis.

% \subsubsection{Empirical data characterization}
% \textcolor{red}{To demonstrate the practicality of our proposed method, we performed the experiments in which Larmor and Rabi sweep were performed on a single SiMOS qubit. By introducing the known offsets we generated $2\times 13$ data set. This experimental information is passed through the proposed method to extract the $\Delta L$ and $\Delta R$ information.
% FIG shows the result. It has x y z things!!!!}

\subsection{Experiment design and characterisation}
\label{sec:experiment}
To keep the results comparable and consistent, we used the same sequence set as in the simulation phase. On a single SiMOS qubit, we performed a Larmor frequency offset experiment by introducing a known $\Delta\mathrm{L}$ while keeping $\Delta\mathrm{R}$ at 0. These experiments were conducted at 13 different Larmor offsets spanning $\pm$300 kHz to explore the range likely to affect our system’s performance. Similarly, we performed a Rabi sweep experiment at 13 values of $\Delta\mathrm{R}$ spanning $\pm$10\%, with $\Delta\mathrm{L}$ fixed at 0, to assess the rotation variations. Together, these experiments constitute a dataset of 26 distinct experiments \cite{guo_superconducting_2025}. Across each experiment, we used 1129 sequences, each with 50 shots. Although the framework can identify Larmor and Rabi frequency offsets, it is not robust at differentiating between noise-driven drifts and coherent offsets. Therefore, Ramsey-style feedback is applied to keep the qubit in the operational regime \cite{dumoulin_stuyck_silicon_2024}. This complete experimental series was conducted on device A, whose characterisation and gate implementations are detailed in \Cref{subsec:device-A}.

\begin{figure}
    \centering
    \includegraphics[width=\linewidth]{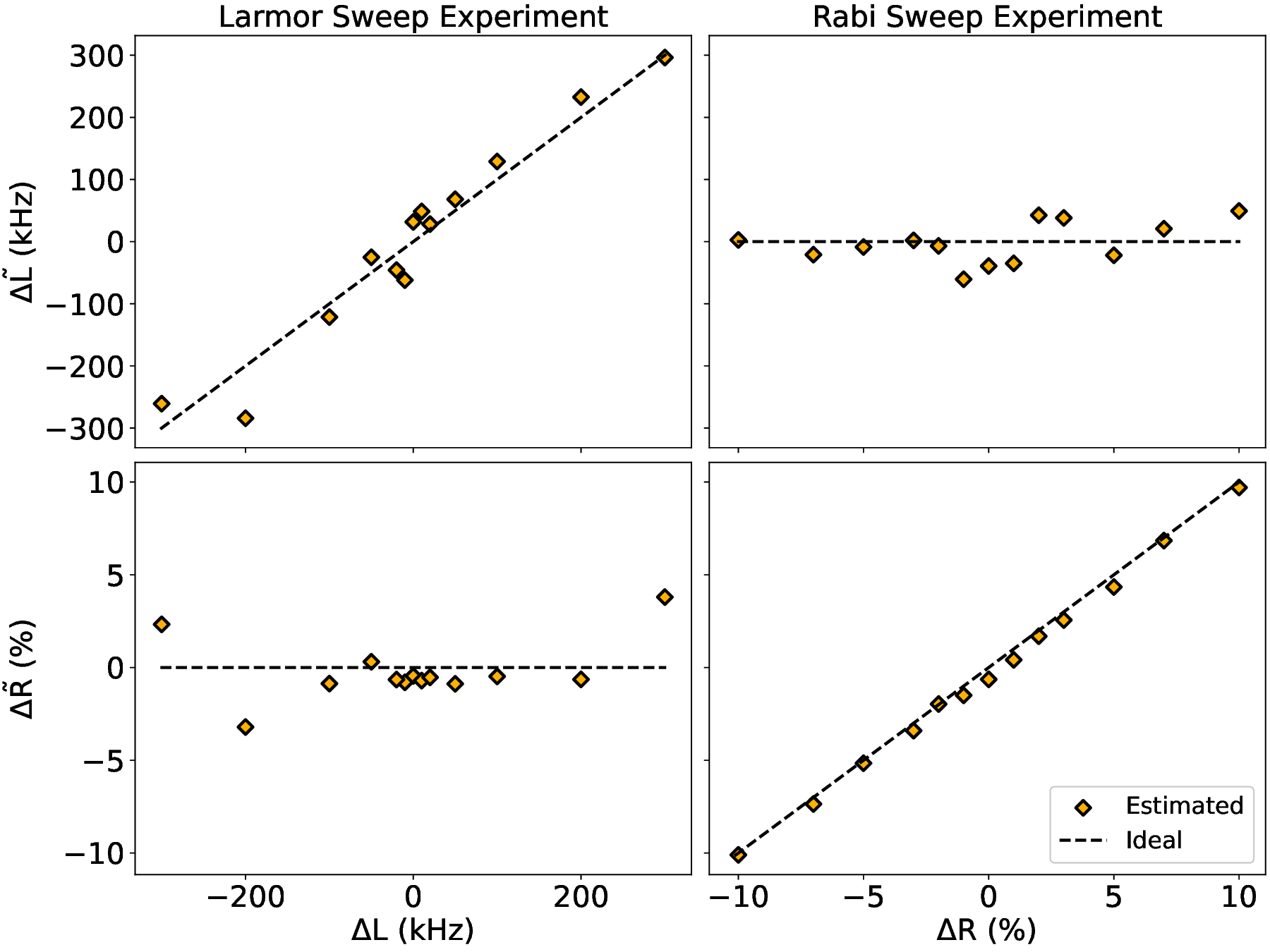}
    \caption{Experimental analysis of the Larmor and Rabi sweep experiments. The quantities $\Delta\mathrm{L}$ and $\Delta\mathrm{R}$ denote the experimentally applied Larmor and Rabi offsets, respectively, while $\Delta\tilde{\mathrm{L}}$ and $\Delta\tilde{\mathrm{R}}$ represent their estimated values. In Larmor sweep experiments, only the Larmor frequency offset is applied; therefore, the ideal condition is $\Delta\mathrm{L} = \Delta\tilde{\mathrm{L}}$, as indicated by the dotted line, with $\Delta\mathrm{R} = 0$. In contrast, for Rabi sweep experiments, the ideal scenario is $\Delta\mathrm{R} = \Delta\tilde{\mathrm{R}}$ and $\Delta\mathrm{L} = 0$.}
    \label{fig: experiment-data}
\end{figure}

\Cref{fig: experiment-data} presents a comparison between the applied offsets and the estimated parameters for both the Larmor and Rabi offset experimental series. 
\begin{itemize}
\item In \textit{Larmor offset experiments}, the estimated Larmor offsets ($\Delta\tilde{\mathrm{L}}$) approach the diagonal ideal line in the graph. As no Rabi offset was applied in this experimental series, the estimated Rabi values remain near zero. The mean absolute error (MAE) between $\Delta\mathrm{L}$ and  $\Delta\tilde{\mathrm{L}}$ is $\sim$~31.5 kHz, while the MAE between the $\Delta\mathrm{R}$ and estimated Rabi offset ($\Delta\tilde{\mathrm{R}}$) is $\sim$~1.2\%.
\item Conversely, in the \textit{Rabi offset experiments}, the $\Delta\tilde{\mathrm{R}}$ approach the $\Delta\mathrm{R}$ on the diagonal, while the $\Delta\tilde{\mathrm{L}}$ remain near zero. The MAE is $\sim$~26.8 kHz and $\sim$~0.36\% for $\Delta\tilde{\mathrm{L}}$ and $\Delta\tilde{\mathrm{R}}$, respectively.
\end{itemize}
These results demonstrate that the estimates provided by the proposed methodology are generally consistent with the applied offsets, and the $\Delta\tilde{\mathrm{L}}$ and $\Delta\tilde{\mathrm{R}}$ can be determined directly from the measurement outcomes.

\subsection{Integrating tool as a feedback}
\label{sec:feedback}

The tool’s ability to estimate Larmor and Rabi offsets demonstrates its suitability for feedback-loop implementation. This would enable the overall system to take remedial steps in experimental settings should these offsets arise. As a proof of concept, we therefore integrated the tool into the experiments and evaluated it as a feedback mechanism to fine-tune qubit parameters for subsequent experiments.

Initially, the experiment is conducted with deliberately introduced known offsets. After this initial run, the tool estimated $\Delta\mathrm{L}$ and $\Delta\mathrm{R}$ and provided corrective measures, which were then applied in the next experiment. The outcomes from both the initial and corrected runs are compared, enabling a quantitative assessment of the tool's error-mitigation capability. 
% \textcolor{red}{In addition to the proposed feedback mechanism, adiabatic tangentially modulated (ATM) pulse based feedback \cite{oren_approaching_2026} was implemented alongside estimation-based feedback in the following experiments. This is done to eliminate unwanted errors beyond the targeted Larmor and Rabi offsets, preserving qubit integrity. It also establishes the \textit{True} (experimentally applied) offsets and corrects any miscalibrations, ensuring that the study remains tightly controlled around $\Delta\mathrm{L}$ and $\Delta\mathrm{R}$.}

The method is intended for use at scale, where drifts are minimised by design or alternative methods, and is primarily focused on addressing fixed calibration errors. Therefore, in addition to the proposed feedback mechanism, adiabatic tangentially modulated (ATM) pulse-based feedback~\cite{oren_approaching_2026} is implemented to operate in the background,  enabling characterisation of the framework for its intended use. This approach keeps the study controlled around $\Delta\mathrm{L}$ and $\Delta\mathrm{R}$. Moreover, this ATM feedback offers independent verification of the experimentally applied offset values. These verified outputs subsequently serve as the reference for comparison with the estimated values.

This feedback analysis is conducted on two quantum devices (device B and device C) and each performing a different type of experiment (GST and QPT) to extensively evaluate the performance of the tool and its feedback functionality. The device characterisation and gate implementation details can be found in \Cref{subsec:device-B} and \Cref{subsec:device-C} for device B and C, respectively.
In this analysis, we set $n=1$ in \Cref{alg: multi-run-optim} to prioritise the framework's feedback behaviour instead of performing a sensitivity analysis. However, repeated trials can be performed at the cost of computational resources to improve the likelihood of convergence.

\subsubsection{Feedback analysis on device B}

Feedback analysis on device B is conducted using GST sequences along with modifications to the $\Delta\mathrm{L}$ and $\Delta\mathrm{R}$ parameters. In this analysis, the tool assigns random values within the physical bounds to $\Delta\mathrm{L}$ and $\Delta\mathrm{R}$, then executes the sequences on the quantum device. The tool then ingests the resulting data to estimate the corresponding applied parameters. Once an offset is detected, the tool corrects $\Delta\mathrm{L}$ and/or $\Delta\mathrm{R}$ and the experiment is repeated using the refined values. This process iteratively reduces the offsets and progressively optimises device performance. For feedback analysis, three types of experiments are performed to evaluate its performance.

\begin{figure}
    \centering
    \includegraphics[width=\linewidth]{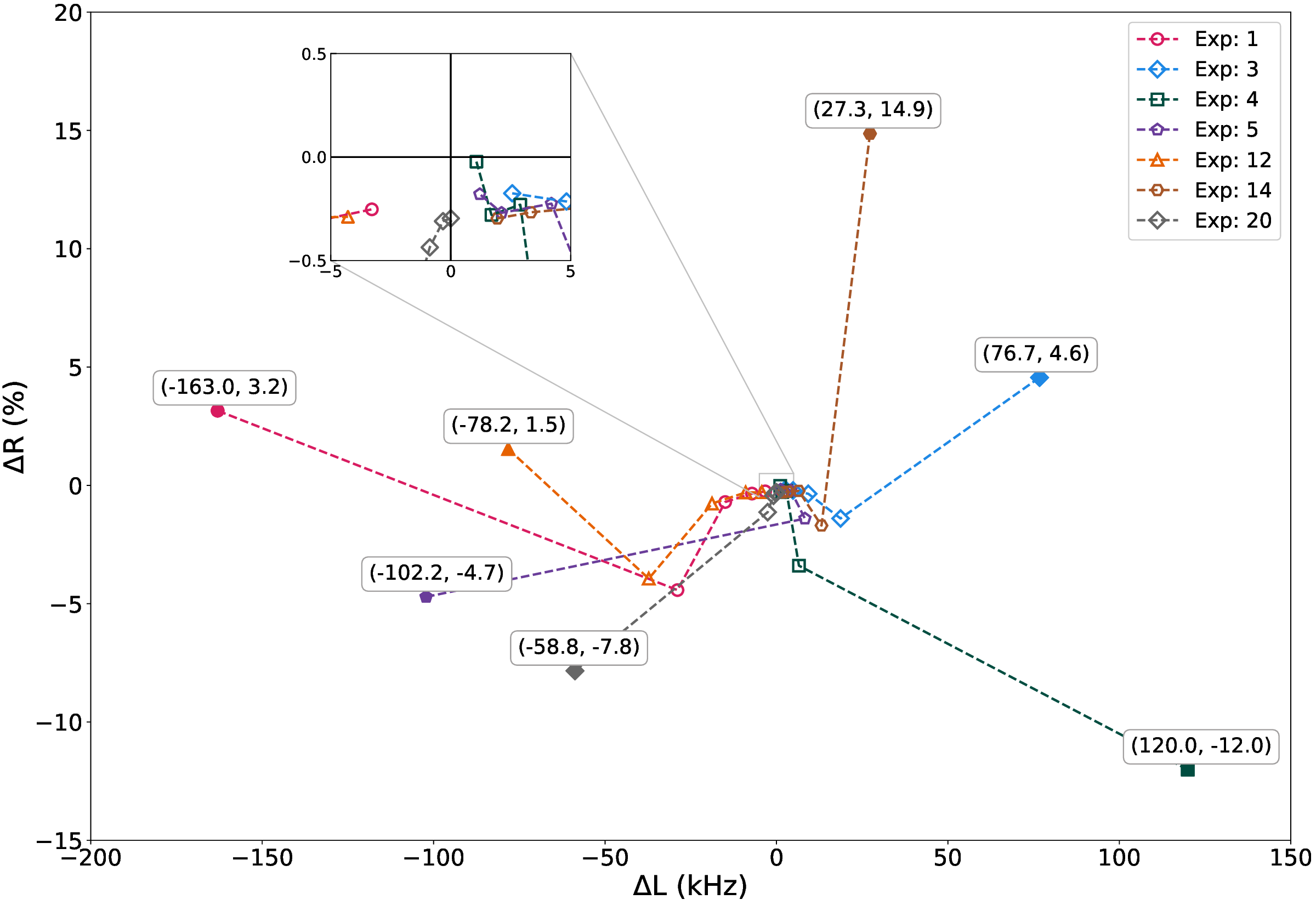}
    \caption{Feedback analysis is performed on 20 experiments with varying initialisations; of these, 7 are illustrated here. All of the experiments are conducted on device B. The experiments converge to (0,0), indicating that no offsets are present in either the Larmor or Rabi frequencies once they are corrected using this feedback activity.}
    \label{fig:both-feedback-only-7}
\end{figure}

\begin{enumerate}
\item \textbf{Larmor feedback experiments:} In this experimental series, random values are assigned to $\Delta\mathrm{L}$ while keeping $\Delta\mathrm{R}$ at 0. This procedure evaluates the feedback performance of the tool under $\Delta\mathrm{L}$ errors only. We tested the feedback behaviour on 20 random $\Delta\mathrm{L}$ initialisations. \Cref{fig:larmor_and_rabi_feedback}(a) illustrates the convergence graph of $\Delta\mathrm{L}$ towards no offset (ideal correction).

\item \textbf{Rabi feedback experiments:} Similarly, random $\Delta\mathrm{R}$ values are added during the experiment initialisation while $\Delta\mathrm{L}=0$. This checks the method’s capability when only $\Delta\mathrm{R}$ error appears. In this experiment, we tested 20 different $\Delta\mathrm{R}$ values and evaluated the tool. \Cref{fig:larmor_and_rabi_feedback}(b) shows the convergence graph of $\Delta\mathrm{R}$.

 \item \textbf{Two-axis feedback experiments:} We conducted 20 experiments with different initialisations of $\Delta\mathrm{L}$ and $\Delta\mathrm{R}$ simultaneously. After the iterative feedback loops, the results converge towards (0,0).  \Cref{fig:both-feedback-only-7} shows 7 of the 20 experiments performed. For complete results of all 20 experiments, refer to \Cref{fig:appendix_both_feedback}. To independently validate the findings, we performed Rabi-Chevron experiments after each correction to show that the system indeed converges to the desired solution. The detailed illustrations for these experiments can be found in \Cref{fig:both_fb_1of4,fig:both_fb_2of4,fig:both_fb_3of4,fig:both_fb_4of4}.

\begin{figure}
    \centering
    \includegraphics[width=\linewidth]{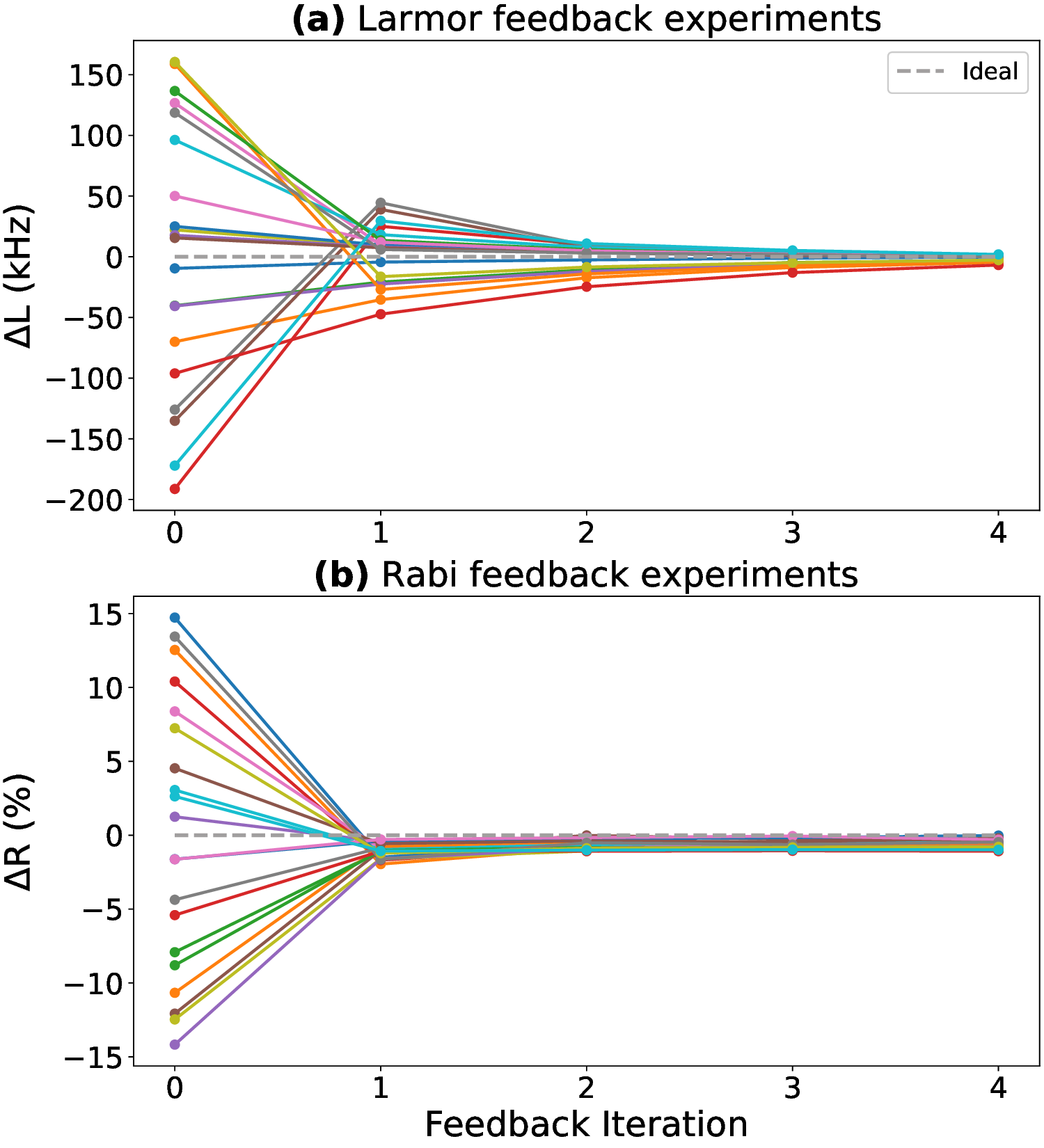}
    \caption{(a) Feedback experiments when only $\Delta\mathrm{L}$ is applied and $\Delta\mathrm{R}=0$.  (b) Feedback experiments when only $\Delta\mathrm{R}$ is applied and $\Delta\mathrm{L}=0$.  }
    \label{fig:larmor_and_rabi_feedback}
\end{figure}

 Out of the 20 feedback experiments performed, only one failed to converge (experiment 17). This is because evolutionary algorithms inherently depend on initial conditions and may converge to local minima if the error surface is complex. Since the feedback analysis is conducted by setting ${n=1}$ of multi-run, this choice also contributed to the single observed convergence failure. In the parameter variability investigation for experiment 17, we found ${\Delta\mathrm{L_0} = 734.81\pm 837.94\ \mathrm{Hz}}$ and ${\Delta\mathrm{R_0} = -37.85 \pm 9.07\ \%}$. The high standard deviation in $\Delta\mathrm{L}$ indicates that the optimiser got stuck in local minima in the feedback run. This can be mitigated by improving the sensitivity of the algorithm at the expense of computational cost.
 
\end{enumerate}

\subsubsection{Feedback analysis on device C}
To comprehensively evaluate the tool's performance, an independent series of feedback experiments is conducted on device C. This study exclusively addressed the correction of $\Delta\mathrm{L}$ using QPT sequences. This methodology also assesses the tool's generalisability across different quantum devices and sequences. The procedure begins with a predetermined $\Delta\mathrm{L}$ value followed by a QPT experiment. Afterwards, the tool receives the measurement data to estimate and correct the $\Delta\mathrm{L}$. This estimation is repeated four times to observe the system convergence.

To independently verify convergence and confirm that calibration drives $\Delta\mathrm{L}$ toward zero, we conduct one-dimensional Rabi oscillation experiments after calibrating the device. This is done at each tuning step to observe the corrective progression of the feedback. This method provides direct experimental evidence that the feedback protocol consistently moves the system toward optimal calibration. For details, refer \Cref{fig:1d-rabi-feedback}.

\begin{figure}
    \centering
    \includegraphics[width=\linewidth]{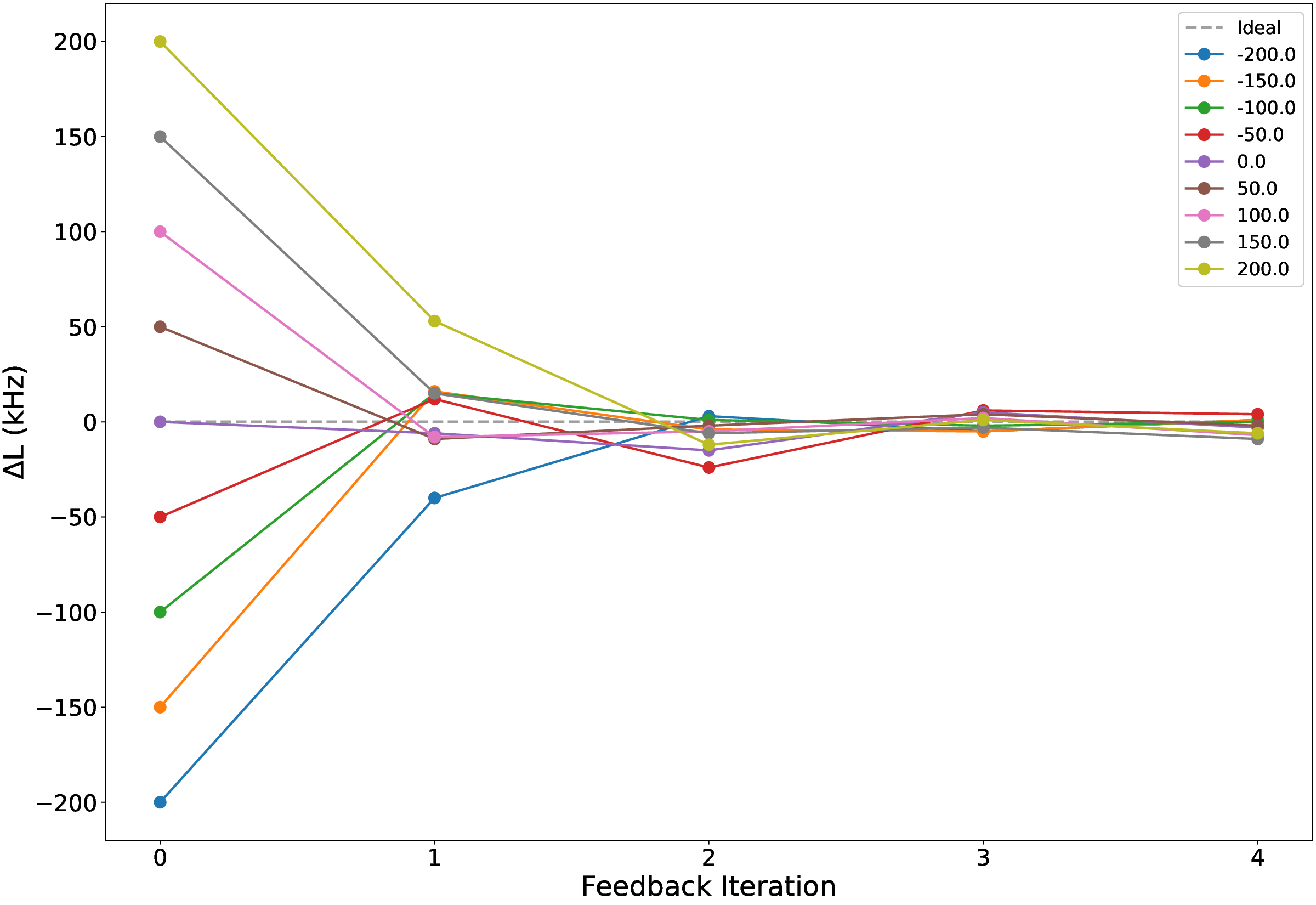}
    \caption{Analysis of Larmor offset correction on device C, using the tool as a feedback mechanism. Initially, the device was knowingly miscalibrated with a specific $\Delta\mathrm{L}$ value. The feedback process was then applied iteratively to estimate and correct the offset, resulting in a device parameter refinement for ideal calibration.}
    \label{fig:larmor-feedback}
\end{figure}

This end-to-end process is repeated for nine distinct initial $\Delta\mathrm{L}$ values. In each trial, the system consistently converges toward the ideal value of zero (i.e., no offset), regardless of the starting point. \Cref{fig:larmor-feedback} illustrates the output of the estimator tool as the feedback is processed.

\section{Discussion}\label{sec:Discussions}
We developed a robust tool to assist experimentalists in the calibration and retuning of quantum devices. In addition to calibration, it facilitates independent analysis of experimental data. It processes quantum gate sequences and associated measurement outcomes to estimate key tuning parameters. Results show the tool’s robustness under varying experimental conditions. The principal findings of this study are summarised as follows:

\begin{enumerate}

\item A tool is developed to estimate $\Delta\mathrm{L}$ and $\Delta\mathrm{R}$ using only the quantum experimental results. It is created using simulated data and experimental results obtained from device A. This tool can be utilised to improve the device performance.

\item A balance between error tolerance and computational speed was found to ensure the system remains accurate and sufficiently fast for practical use by experimentalists. The hyper-parameters can be adjusted as needed to achieve a new balance for specific experimental requirements.

\item Failure cases for this method occur when the Larmor offset is increased substantially. The tool starts to misidentify the parameter as $\Delta\mathrm{L}$ approaches to 1 MHz. At higher offsets, the search space expands considerably. Therefore, to promote rapid convergence, the algorithm compensates by adjusting the Rabi offset parameter, thereby entering an incorrect search regime. Imposing strict bounds can resolve this issue, but this approach requires prior knowledge of the experiment. Although Larmor-frequency drifts exceeding 1 MHz can occur can appear in long-running experiments and at higher temperatures \cite{capannelli_tracking_2025,undseth_hotter_2023}, but for shorter, well-controlled quantum experiments, the observed fluctuations show limited dispersion; hence, they remain consistent with the bounds defined in our study.

\item This tool is evaluated as a feedback mechanism to correct $\Delta\mathrm{L}$ and $\Delta\mathrm{R}$. It is performed on devices B and C using different experimental sequences: GST and QPT, respectively. This approach ensures that the tool remains robust, regularised, and agnostic to both the device and the experiments performed on them. Moreover, the feedback activity demonstrates its practicality and the effectiveness in offset correction.

\item We performed a comparative study between the convergence of $\Delta\mathrm{L}$ and $\Delta\mathrm{R}$ and found that the estimates are slightly biased; $\Delta\mathrm{L}$ takes longer to converge and sometimes overestimates compared to $\Delta\mathrm{R}$. \Cref{fig:compare-larmor-rabi} presents a comparison of $\Delta\mathrm{L}$ and $\Delta\mathrm{R}$. The data is normalised relative to their initial value, $V_0$. This makes the data unitless, facilitating comparison between the two datasets. The deviation could be because of other experimental imperfections, such as relaxation, charge noise, and magnetic field fluctuations~\cite{krantz_quantum_2019}. Since the optimiser is agnostic to the device characteristics, it may interpret these deviations as an apparent Larmor offset, even when they do not originate from an actual frequency mismatch. This could adversely bias the estimates; however, sensitivity analysis needs to be conducted to assess this effect, which is beyond the scope of the present study.

\begin{figure}
    \centering
    \includegraphics[width=\linewidth]{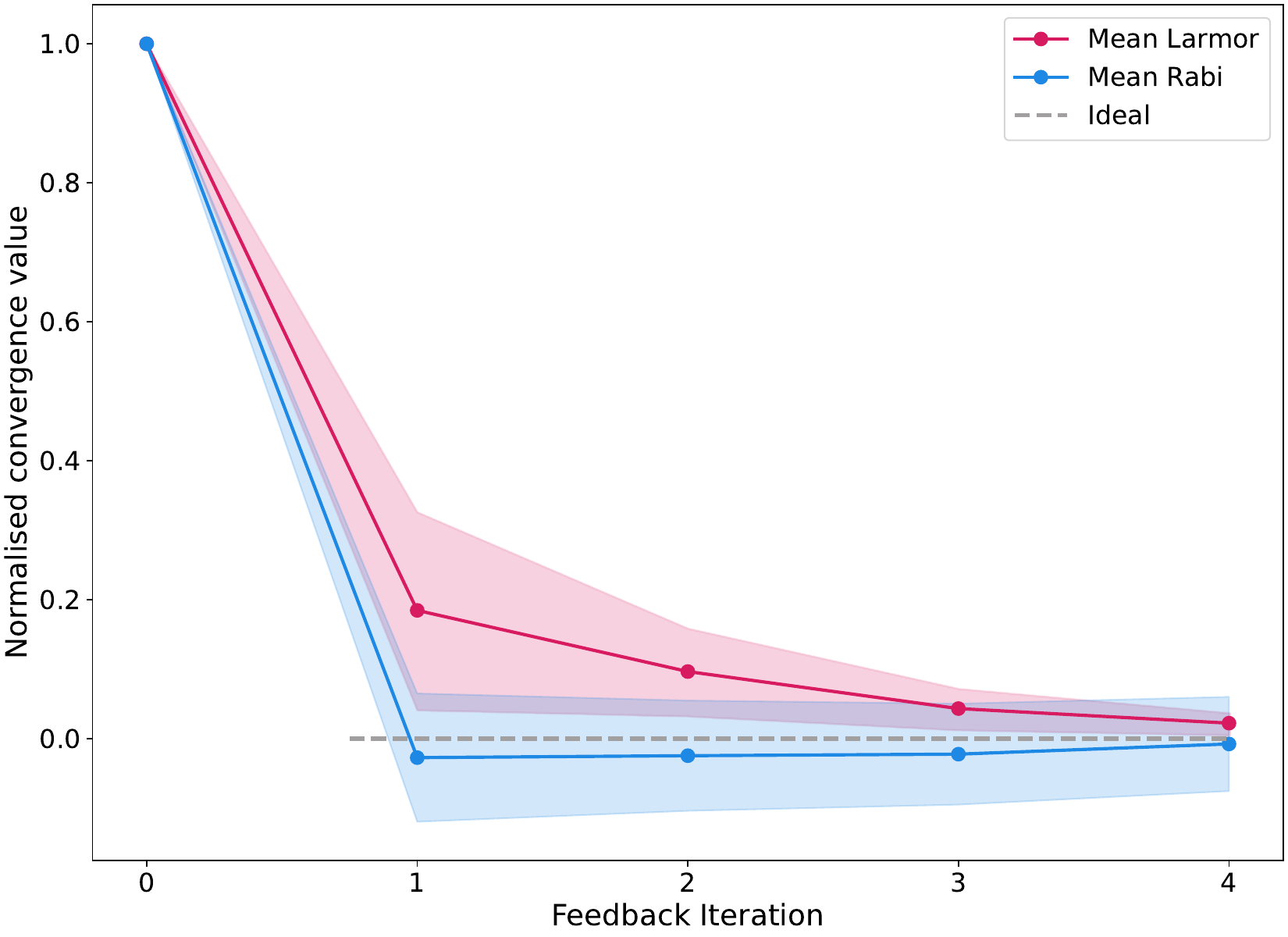}
    \caption{Comparison of convergence between $\Delta\tilde{\mathrm{L}}$ and $\Delta\tilde{\mathrm{R}}$. The shaded region represents the 95\% confidence interval. As the number of iterations increases, both parameters converge toward the ideal offset of zero.}
    \label{fig:compare-larmor-rabi}
\end{figure}

\end{enumerate}

\section{Conclusion}
We have developed a framework to estimate $\Delta\mathrm{L}$ and $\Delta\mathrm{R}$ in spin qubit systems. It is evaluated on both simulated and experimental data. Additionally, it is assessed as a feedback mechanism, offering a method to correct drifts in many-qubit systems where dedicated feedback is not feasible. The framework can also serve as \textit{a posteriori} analysis tool for large quantum circuits to identify errors. It is designed to be entirely gate-based, making it independent of the specific qubit modalities. This methodology can be adapted to other modalities, provided the Hamiltonian and corresponding simulator are appropriately designed. Future work may incorporate SPAM and other noise models into the tool to further improve the estimation of $\Delta\mathrm{L}$ and $\Delta\mathrm{R}$ parameters. Although this addition may reduce the tool’s suitability for feedback applications due to increased computation time, it would improve the study of noise characterisation.

\begin{acknowledgments}
We acknowledge support from the Australian Research Council (FL190100167 and CE170100012) and the US Army Research Office (W911NF-23-10092). The views and conclusions contained in this document are those of the authors and should not be interpreted as representing the official policies, either expressed or implied, of the Army Research Office or the US Government. 
\end{acknowledgments}

% Create the reference section using BibTeX:
% \bibliography{bibliography}
\bibliography{bibliography_v2}

\clearpage
\appendix

\setcounter{figure}{0}
\renewcommand{\thefigure}{A\arabic{figure}}

\section{Device characteristics and gate implementation}
\subsection{Device A}
\label{subsec:device-A}
The qubit experiments are performed on a SiMOS quantum-dot electron-spin-qubit device, which is almost identical to those used in previous studies \cite{vahapoglu_single-electron_2021, vahapoglu_coherent_2022}, except that the gate stack material is aluminium instead of palladium. Although the device can host three quantum dots, it is operated in the $(4,0) \leftrightarrow (3,1)$ double-dot charge regime under the (P2,P3) gates, for the purposes of these experiments. The spin state of the qubit is extracted using Pauli spin blockade (PSB) for spin-to-charge conversion \cite{seedhouse_pauli_2021}, while charge transport is monitored with a nearby single electron transistor (SET). 

\begin{figure}[ht]
  \centering
    \includegraphics[width=\linewidth, angle=0,
      trim=0cm 22cm 3cm 0cm, clip]{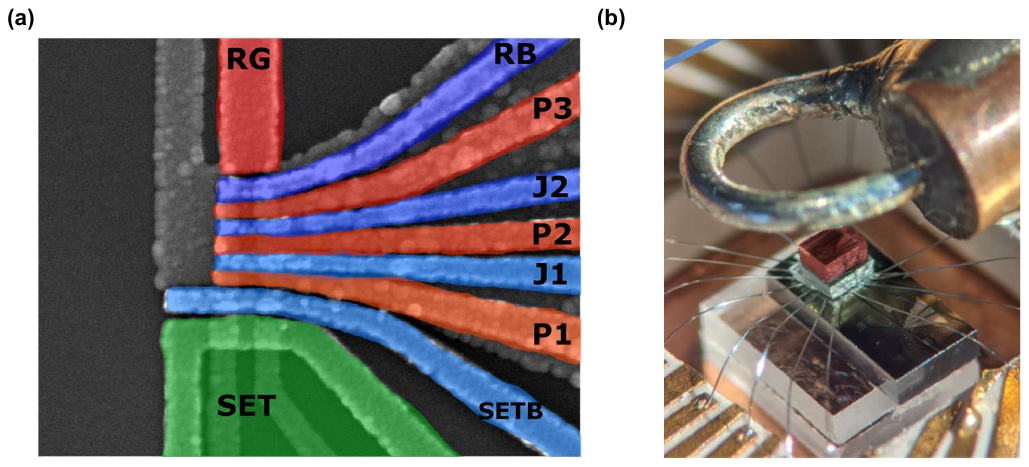}
    \caption[Dielectric resonator device design]{\label{fig:DRdevice}
      Dielectric resonator device design. (a) False-coloured scanning electron microscope image of a device nominally identical to the one presented in this manuscript. (b) Photo of a nominally identical device showing loop coupler, dielectric resonator and silicon chip.}
\end{figure}

The device is measured in a Kelvinox wet dilution refrigerator capable of cooling to a base temperature of 50 mK.
The oscillating driving field ($B_1$) is provided by a Keysight PSG8267D vector signal generator, which is connected to a loop coupler directly above the dielectric resonator \Cref{fig:DRdevice}(b), which operates in its $TE_{11\delta}$ mode at 6.713 GHz. The signal generator's internal mixer is used for I/Q modulation, with I/Q and pulse modulation signals are provided by a Quantum Machines OPX. DC gate bias voltages are supplied using a combination of SIM928 isolated voltage sources and Basel LNHR digital-to-analog converters (DACs). The OPX also generates AC voltage pulses on the P,J and SET top gates. The SET source-to-drain current signal is read with the OPX after amplification with a Basel SP983c I-to-V converter.

An external DC magnetic field ($B_0$) of approximately 0.25 T applies a Zeeman splitting equal to the dielectric resonator's mode frequency. The magnetic field is aligned with the [110] crystallographic axis of the silicon substrate. The qubit used in these experiments resides under the P3 gate, and exhibits a Larmor frequency of 6.713 GHz and a Rabi frequency of approximately 700 kHz. 

For our gate sequences, we use two single-qubit rotations with orthogonal control axes ($X_{\pi/2}$ and $Y_{\pi/2}$) and an identity operation ($I$). The single-qubit gates are implemented with microwave-pulses with different phases provided by I/Q modulation, while the identity gate corresponds to idling the qubit for the duration of one gate~\cite{veldhorst_addressable_2014}. All three gates are set to have identical durations, each equal to one quarter of the Rabi period.

\subsection{Device B}
\label{subsec:device-B}
For this device, the measurements are performed on a SiMOS electron spin-qubit device fabricated on an imec process, similar to the devices described in~\cite{steinacker_industry-compatible_2025}. The device was measured in an ${\mathrm{LD}400}$ dilution refrigerator with a base temperature of ${20\ \mathrm{mK}}$, although previous work on similar setups indicates a measured electron temperature of ${200-300\ \mathrm{mK}}$~\cite{yang_operation_2020}. An external magnetic field of ${0.662\ \mathrm{T}}$ is applied in the plane of the device, in the ${\left[110\right]}$ orientation, using an American Magnetics AMI430 connected to a 6-1-1 vector magnet with persistent mode switch.
 
We use an internally designed multi-channel DAC instrument to generate dc bias voltages, and generate control pulses using the Quantum Machines OPX+ instrument. Pulses were combined using a room-temperature bias-T, with a bandwidth to the device of ${50 \ \mathrm{MHz}}$ through the fridge. Microwave pulses are generated by a Keysight E8267D vector signal generator, using the internal I/Q modulator of the generator controlled by pulses generated by the OPX+.
 
Quantum dots are tuned to the $(3,1)$ charge configuration, with each unpaired electron spin contributing a single qubit. The parity of the state is read by spin-to-charge conversion, using a proximal single-electron transistor (SET) as a charge sensor. The charge state is measured using dc baseband readout, with a room temperature transimpedance amplifier (Basel SP983c) and an integration time of ${100\ \mu\mathrm{s}}$.
 
The Larmor frequency of the qubit is ${18.418\ \mathrm{GHz}}$, and the measured $T_1$, $T_2^*$ and $T_2$~Hahn times are $2.3\ \mathrm{s},\ 55\ \mu\mathrm{s\ and\ } 720\ \mu\mathrm{s}$ respectively. During the measurement sequence, the pulse amplitude and the applied ESR frequency is corrected using fast Rabi amplitude feedback and Larmor frequency feedback~\cite{dumoulin_stuyck_silicon_2024, oren_approaching_2026}. A known offset may be applied to either Rabi amplitude or applied ESR frequency for the purpose of testing the performance of the framework.

\subsection{Device C}
\label{subsec:device-C}
An Oxford Instruments K100 Kelvinox dilution refrigerator was used for the measurements. A static magnetic field \mbox{$(B_{0}=700\ \text{mT})$}, pointed along the crystallographic direction $\left[1\bar{1}1\right]$, was set by a single-axis solenoid electromagnet. Quantum Machines OPX+ generated fast pulses for charge control, and QDevil QDAC-II provided dc biasing. Low-pass filters at 20 Hz for the DC lines and 400 MHz for the pulsed line signals were applied at the mixing chamber. Qubit readout was performed via Pauli Spin Blockade (PSB) using a dc-SET as a charge sensor. For further details refer \cite{ahsan_fast_2026} and it corresponds to device C in \cite{steinacker_industry-compatible_2025}.

\begin{figure*}
    \centering
\includegraphics[width=\linewidth]{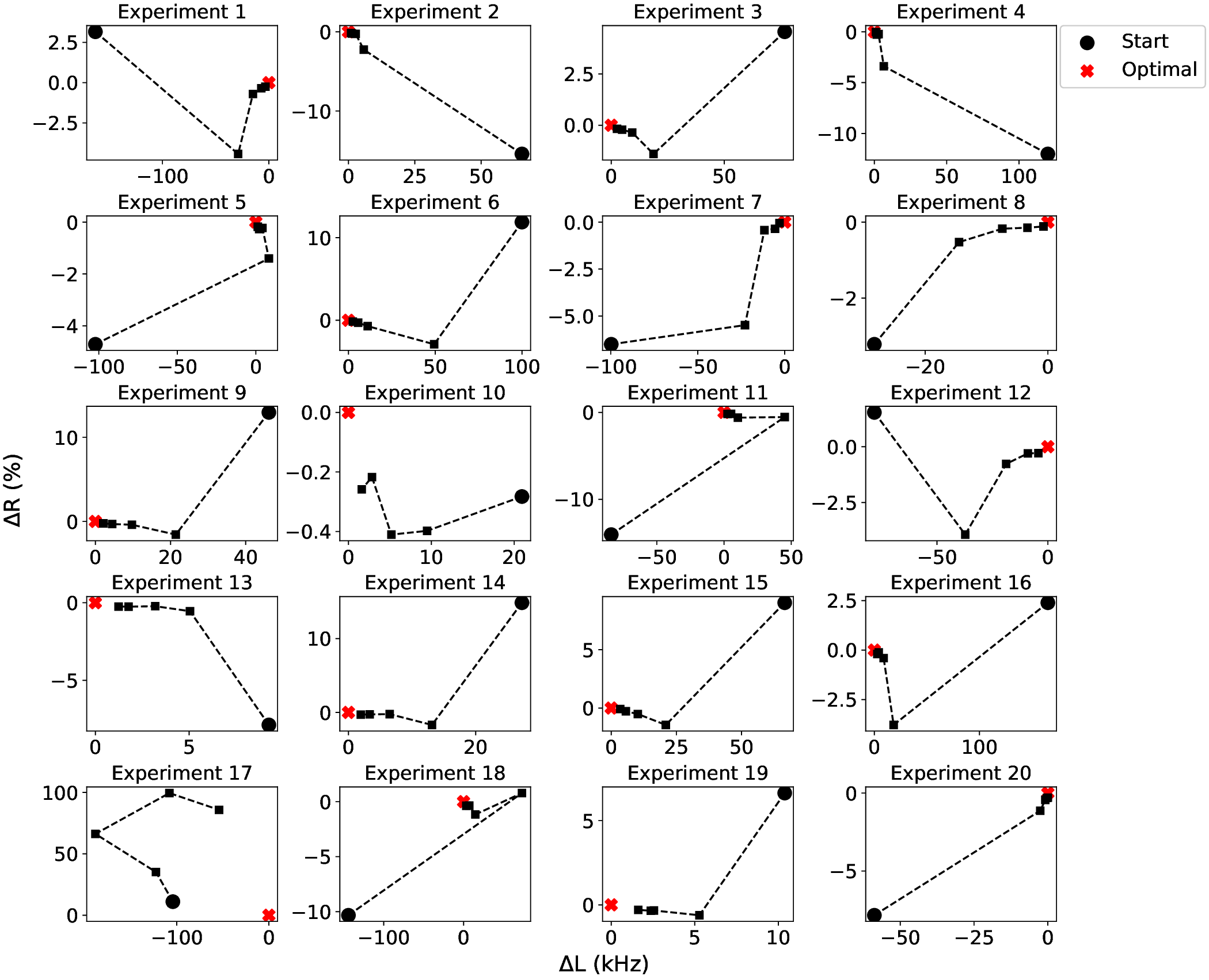}
    \caption{Results of all feedback experiments conducted on device B. The procedure simultaneously corrects both Larmor and Rabi frequency offsets. The results converging to (0,0) show that the feedback mechanism iteratively applied the new corrections effectively. Out of the 20 experiments, only one (ID: 17) did not initially converge to 0 due to the optimiser selecting incorrect remedial steps, which pushed the system into an unstable regime.}
    \label{fig:appendix_both_feedback}
\end{figure*}

\begin{figure*}
    \centering
    \includegraphics[width=\linewidth]{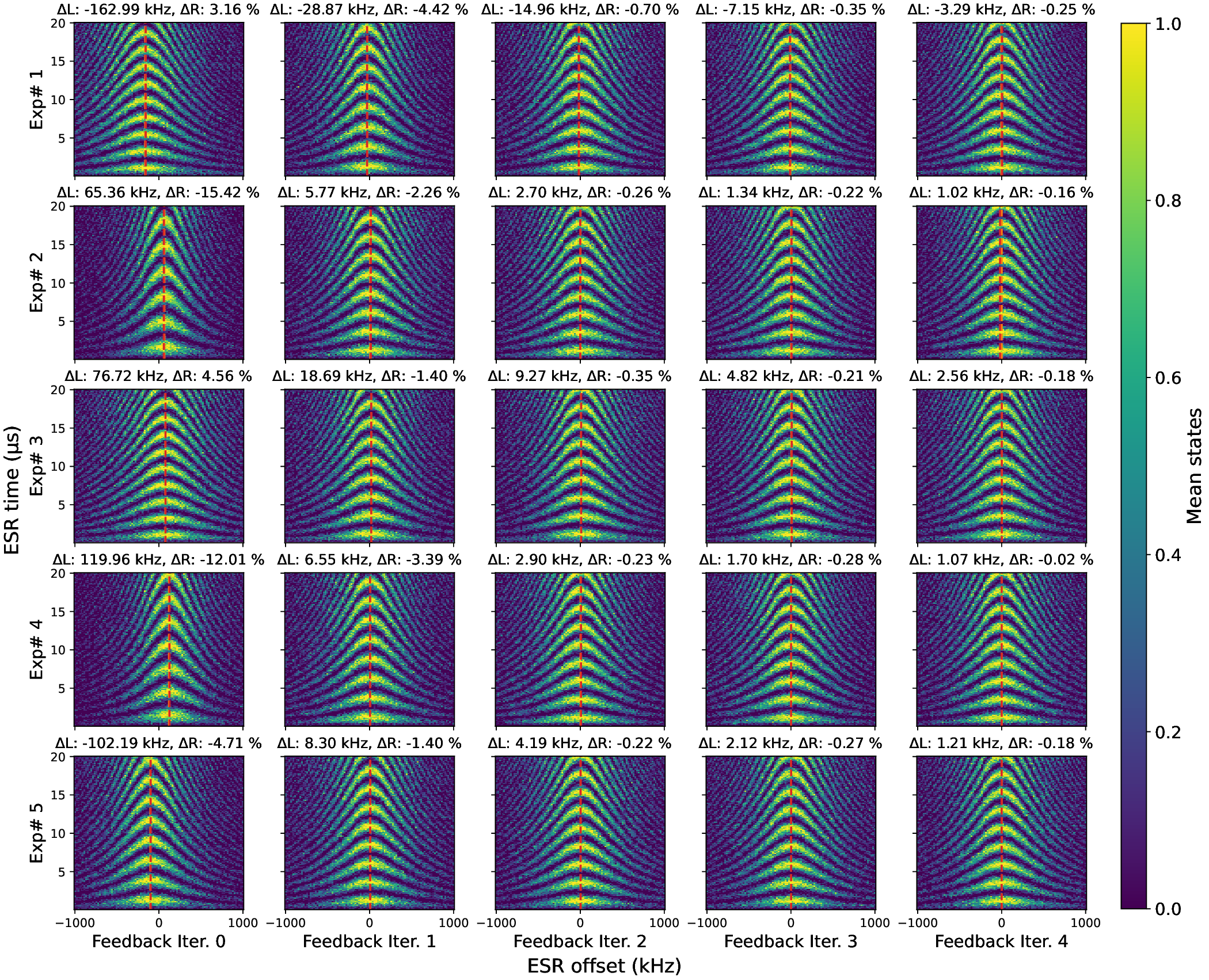}
    \caption{Rabi-Chevron experiments conducted on device B for the feedback case when both offsets ($\Delta\mathrm{L}$ and $\Delta\mathrm{R}$) are corrected simultaneously. (1/4)}
    \label{fig:both_fb_1of4}
\end{figure*}

\begin{figure*}
    \centering
    \includegraphics[width=\linewidth]{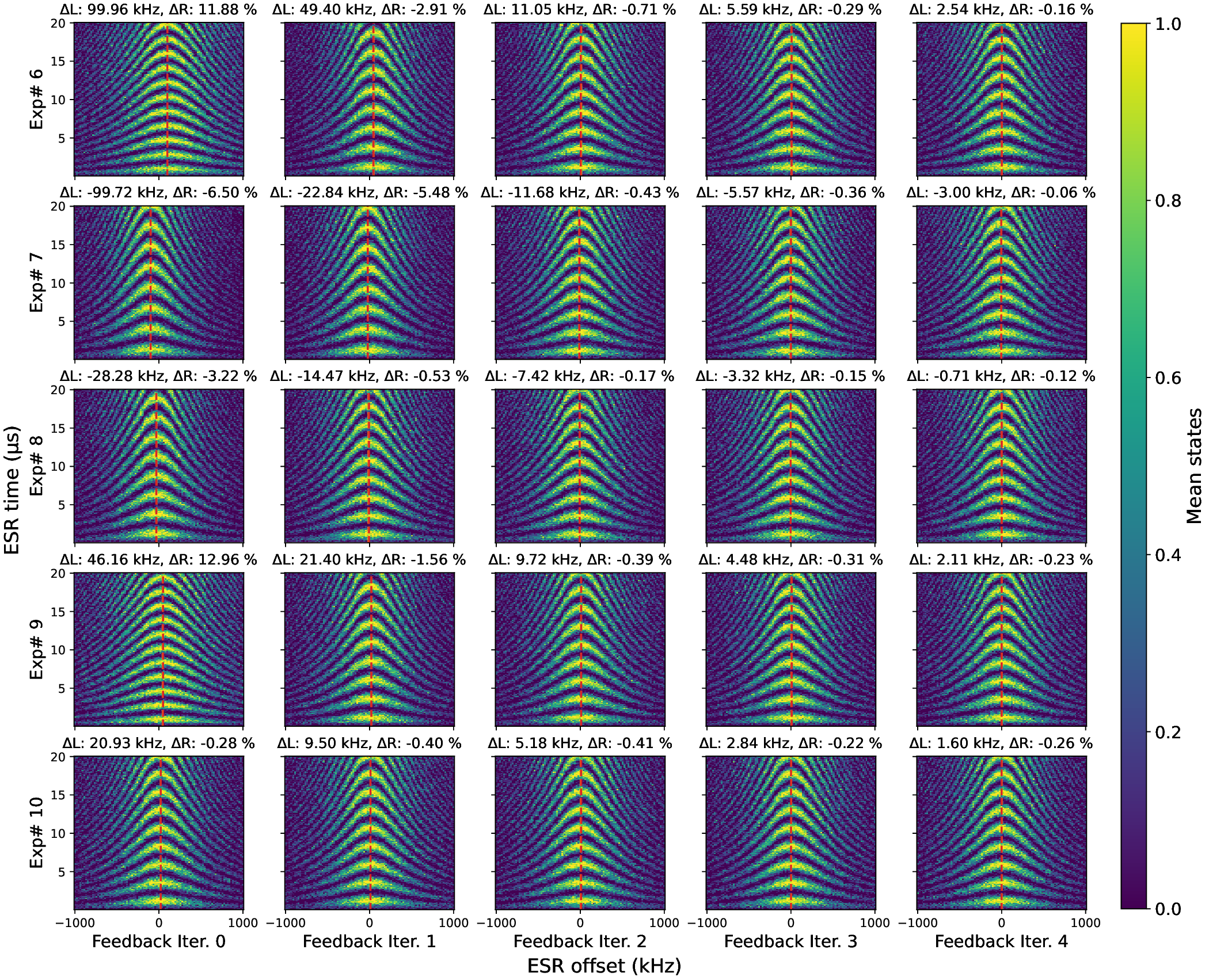}
    \caption{Rabi-Chevron experiments conducted on device B for the feedback case when both offsets ($\Delta\mathrm{L}$ and $\Delta\mathrm{R}$) are corrected simultaneously. (2/4)}
    \label{fig:both_fb_2of4}
\end{figure*}

\begin{figure*}
    \centering
    \includegraphics[width=\linewidth]{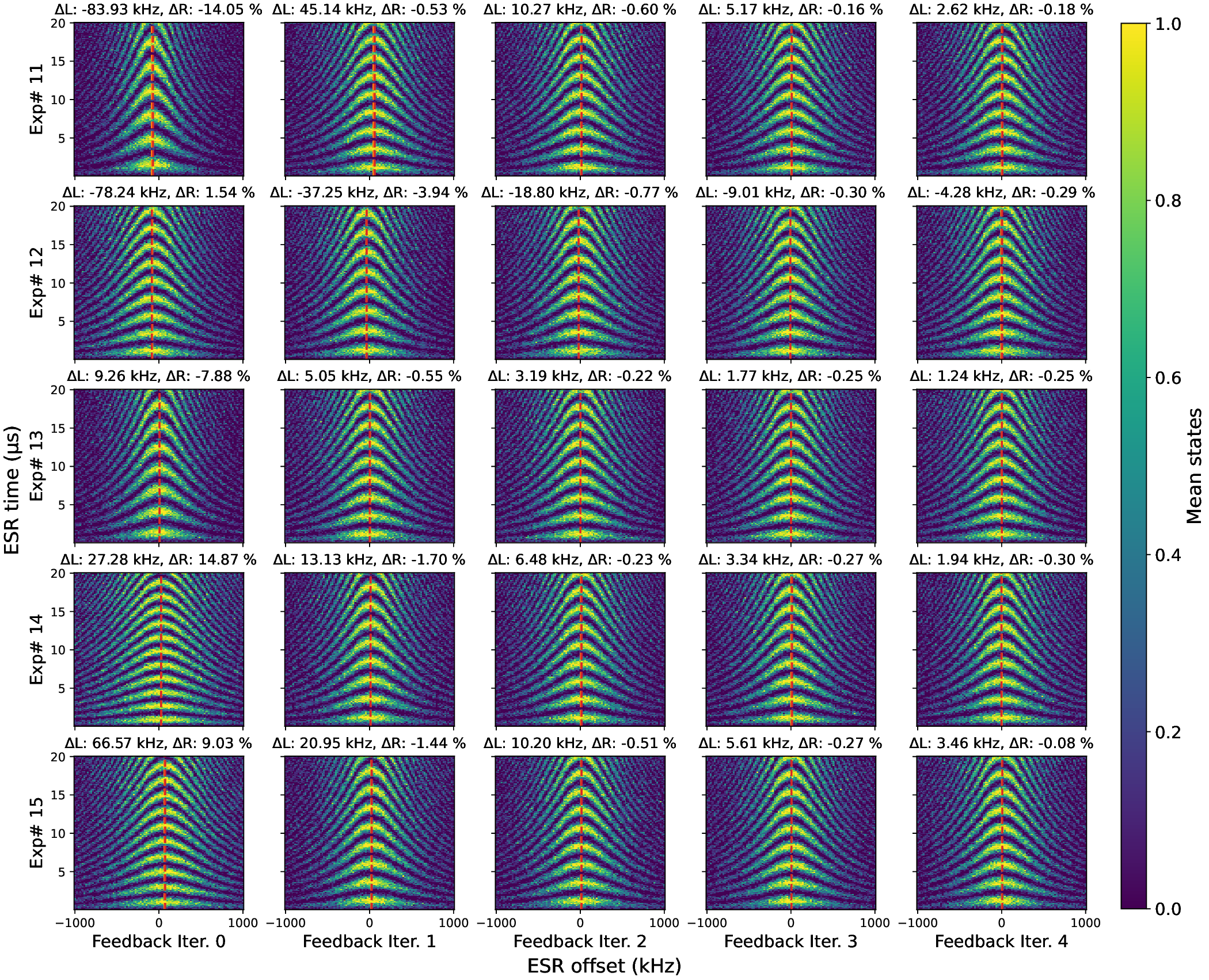}
    \caption{Rabi-Chevron experiments conducted on device B for the feedback case when both offsets ($\Delta\mathrm{L}$ and $\Delta\mathrm{R}$) are corrected simultaneously. (3/4)}
    \label{fig:both_fb_3of4}
\end{figure*}

\begin{figure*}
    \centering
    \includegraphics[width=\linewidth]{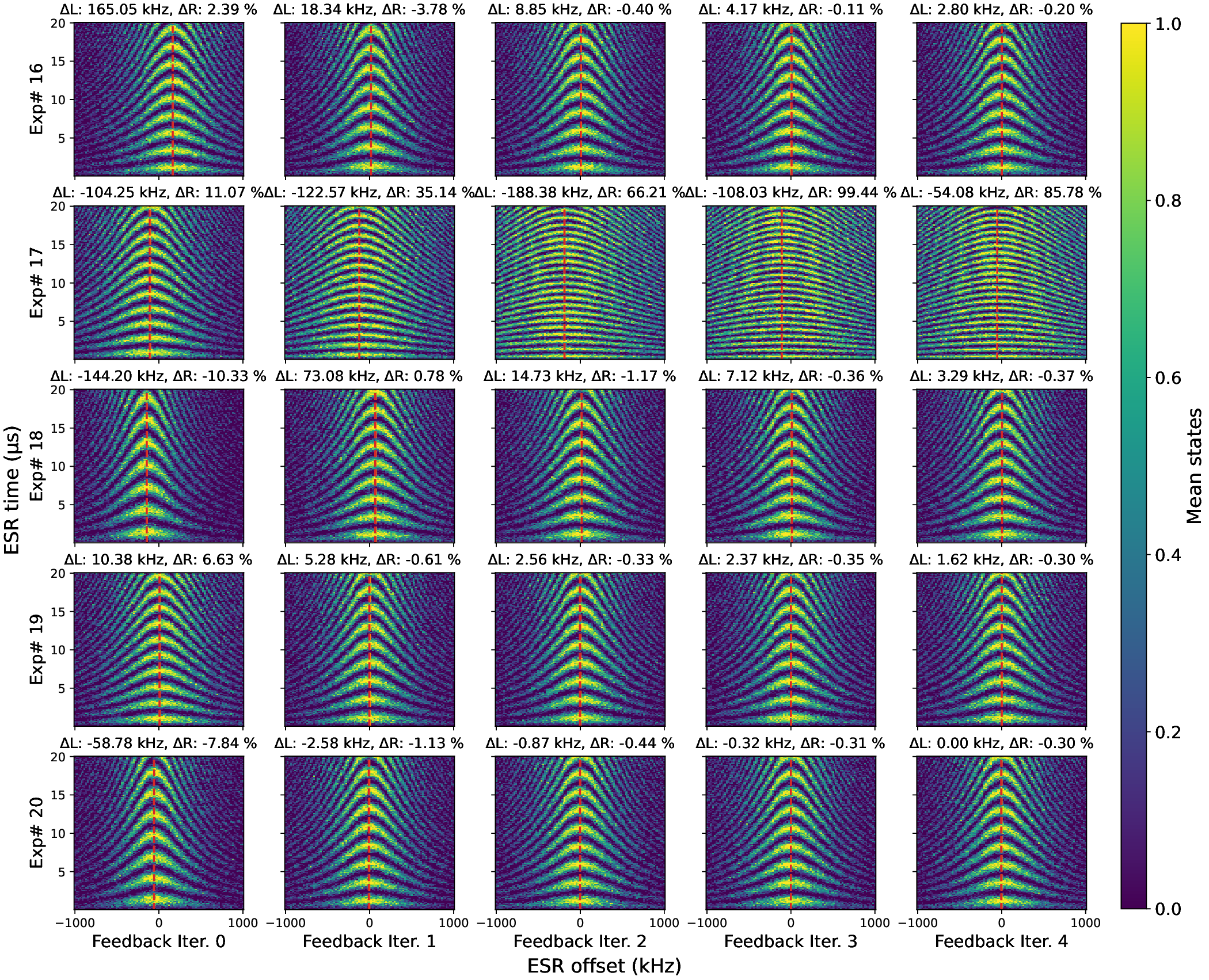}
    \caption{Rabi-Chevron experiments conducted on device B for the feedback case when both offsets ($\Delta\mathrm{L}$ and $\Delta\mathrm{R}$) are corrected simultaneously. (4/4)}
    \label{fig:both_fb_4of4}
\end{figure*}

\begin{figure*}
    \centering
    \includegraphics[width=\linewidth]{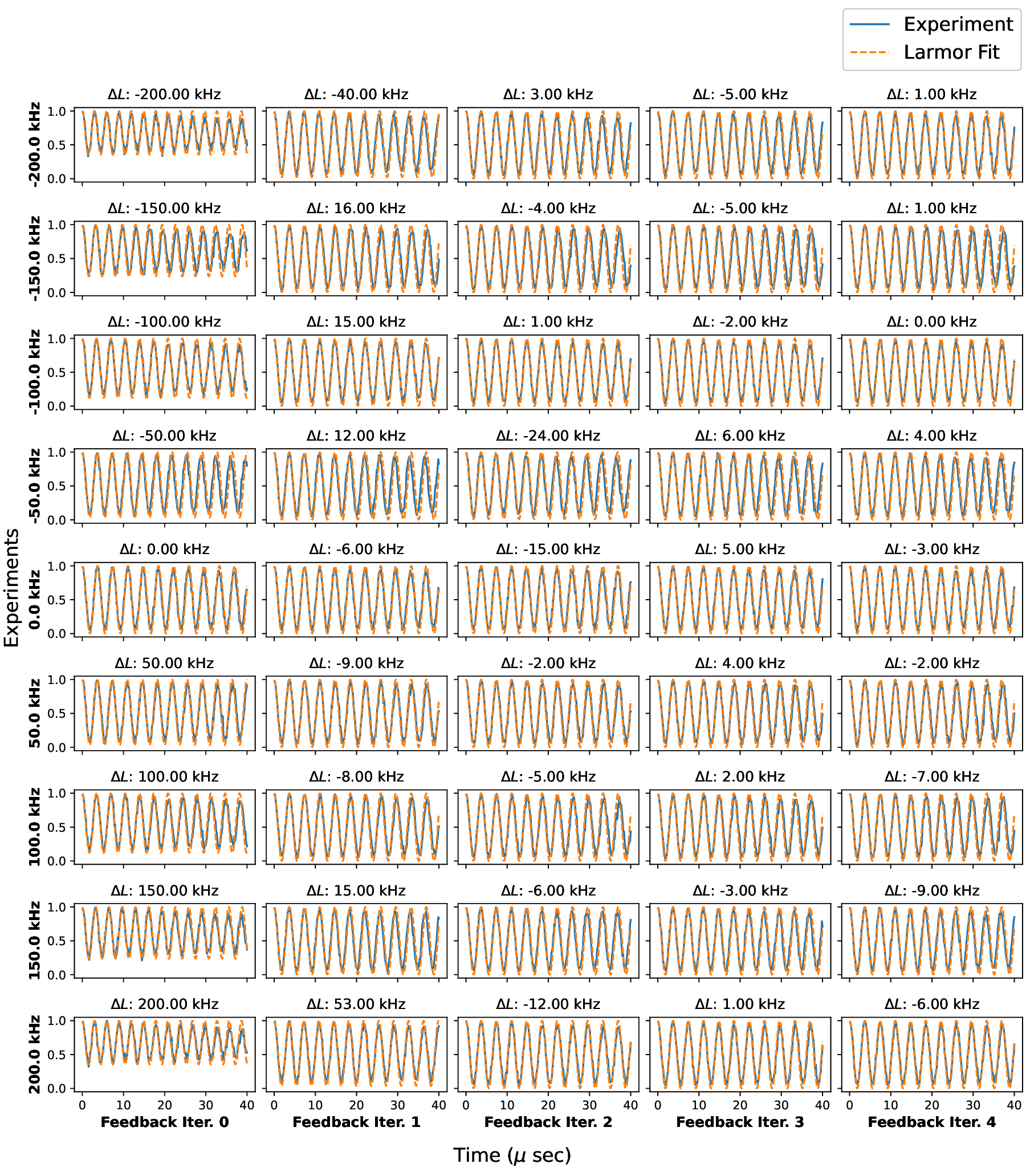}
    \caption{A series of Rabi oscillation experiments are conducted on device C to independently validate the device's detuning in Larmor offset measurements. After receiving updated $\Delta\mathrm{L}$ values from the calibration tool, the experimental framework automatically recalibrated the device to the corresponding frequency before each Rabi experiment. These oscillations for all examined Larmor offsets were consistently well described by a Rabi frequency of $\Omega_R=270.33\ \mathrm{kHz}$. As all experiments converge towards $\Delta\mathrm{L}=0$, this indicates successful automated recalibration and offset correction.}
    \label{fig:1d-rabi-feedback}
\end{figure*}

\end{document}